\documentclass[aps,prl,reprint,amsmath,amssymb,superscriptaddress,nofootinbib,floatfix]{revtex4-2}
\ifdefined\pdftrailerid\pdftrailerid{}\fi
\ifdefined\pdfinfoomitdate\pdfinfoomitdate=1\fi
\ifdefined\pdfsuppressptexinfo\pdfsuppressptexinfo=-1\fi

\usepackage{graphicx}
\usepackage{bm}
\usepackage{microtype}
\usepackage{mathtools}
\usepackage{needspace}
\usepackage{hyperref}
\hypersetup{hidelinks,pdftitle={Fractional Timestep Errors from Collision-Partner Averaging in Conservative Pairwise Monte Carlo}}

\newcommand{\dd}{\mathrm d}
\newcommand{\Dt}{\Delta t}
\newcommand{\eps}{\varepsilon}
\newcommand{\Order}{\mathcal O}

\newcommand{\avg}[1]{\left\langle #1\right\rangle}

\begin{document}

\title{Fractional Timestep Errors from Collision-Partner Averaging in Conservative Pairwise Monte Carlo}

\author{Zhengqin Zhu}
\affiliation{State Key Laboratory of Advanced Electromagnetic Technology, International Joint Research Laboratory of Magnetic Confinement Fusion and Plasma Physics, School of Electrical and Electronic Engineering, Huazhong University of Science and Technology, Wuhan 430074, China}
\author{Zhonghe Jiang}
\email{zhhjiang@hust.edu.cn}
\affiliation{State Key Laboratory of Advanced Electromagnetic Technology, International Joint Research Laboratory of Magnetic Confinement Fusion and Plasma Physics, School of Electrical and Electronic Engineering, Huazhong University of Science and Technology, Wuhan 430074, China}
\author{Wei Jiang}
\affiliation{School of Physics, Huazhong University of Science and Technology, Wuhan 430074, China}
\author{Hanlin Li}
\affiliation{State Key Laboratory of Advanced Electromagnetic Technology, International Joint Research Laboratory of Magnetic Confinement Fusion and Plasma Physics, School of Electrical and Electronic Engineering, Huazhong University of Science and Technology, Wuhan 430074, China}
\author{Shengyao Deng}
\affiliation{State Key Laboratory of Advanced Electromagnetic Technology, International Joint Research Laboratory of Magnetic Confinement Fusion and Plasma Physics, School of Electrical and Electronic Engineering, Huazhong University of Science and Technology, Wuhan 430074, China}
\author{Ziyang Wu}
\affiliation{State Key Laboratory of Advanced Electromagnetic Technology, International Joint Research Laboratory of Magnetic Confinement Fusion and Plasma Physics, School of Electrical and Electronic Engineering, Huazhong University of Science and Technology, Wuhan 430074, China}
\author{Junhui Yang}
\affiliation{State Key Laboratory of Advanced Electromagnetic Technology, International Joint Research Laboratory of Magnetic Confinement Fusion and Plasma Physics, School of Electrical and Electronic Engineering, Huazhong University of Science and Technology, Wuhan 430074, China}
\author{Xudong Zhang}
\affiliation{State Key Laboratory of Advanced Electromagnetic Technology, International Joint Research Laboratory of Magnetic Confinement Fusion and Plasma Physics, School of Electrical and Electronic Engineering, Huazhong University of Science and Technology, Wuhan 430074, China}
\author{Ya Zhang}
\email{yazhang@whut.edu.cn}
\affiliation{Department of Physics, Wuhan University of Technology, Wuhan 430070, China}

\date[]{}

\begin{abstract}
Conservative pairwise Monte Carlo preserves momentum and energy exactly and recovers the Landau limit at fixed $u>0$, yet its small-step expansion is nonuniform near $u=0$. With encounter strength $\propto\Dt/u^3$, finite-angle scattering of nearly comoving pairs produces $\Order(\Dt^{2/3})$ errors in partner-averaged drift and diffusion-tensor trace. In constrained steady-drag tests, Nanbu's drag coefficient is 6--13\% below Landau; step halving can understate the remaining error. A nonnegative kernel cancels the leading term in both responses but cannot match every weighted Legendre moment.
\end{abstract}

\maketitle

Binary collision algorithms connect microscopic pair updates to collisional relaxation and transport in plasma and star cluster simulations~\cite{TakizukaAbe1977,Nanbu1997,Angus2023Implicit,Henon1971,Giersz1998,Rodriguez2022}.  Each pair update preserves momentum and energy exactly, but this conservation and recovery of the Landau limit at fixed relative speed do not determine timestep convergence after averaging over moving collision partners.  In Coulomb and H\'enon Monte Carlo, the dimensionless strength $s=K\Dt/u^3$ diverges as $u\to0$.  At every fixed $u>0$, $s\to0$ as $\Dt\to0$, but pairs with $u\sim(K\Dt)^{1/3}$ still scatter through finite angles in a shrinking region of velocity space.  The fixed-$u$ expansion is therefore nonuniform under collision-partner averaging.

\begin{figure*}[t]
 \includegraphics[width=\textwidth]{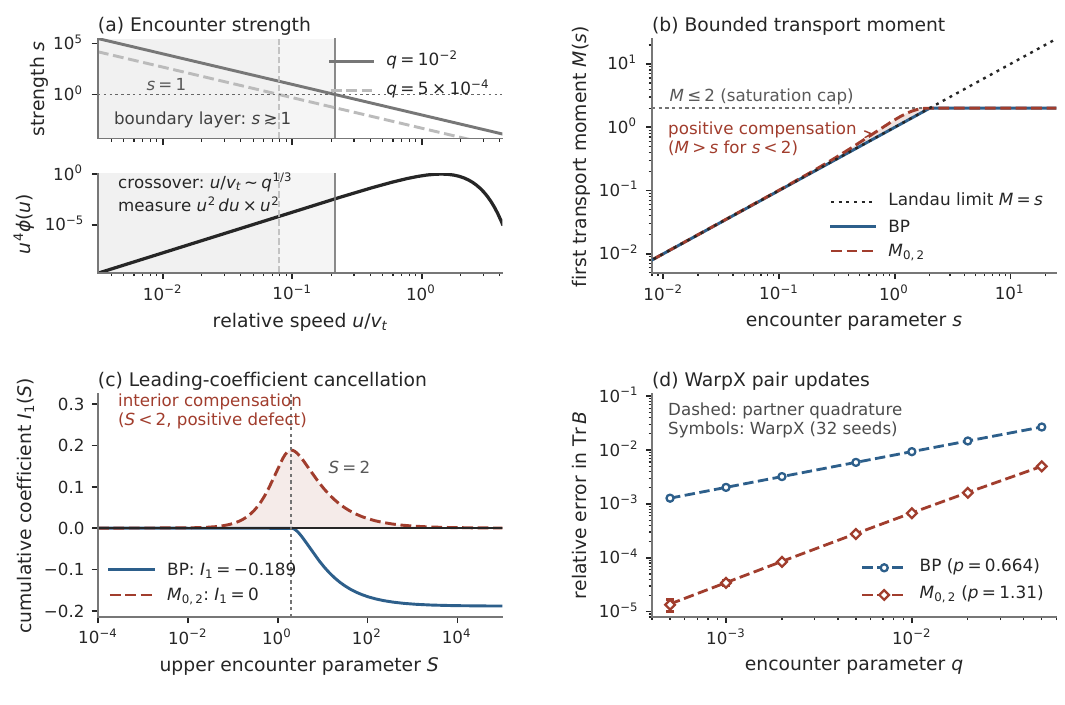}
 \caption{Boundary layer and cancellation in selected responses.  (a) The inverse-cubic scaling and effective $u^4\,\dd u$ weight select $u/v_t\sim q^{1/3}$.  (b,c) The compensated kernel rises above $M=s$ before reaching the BP cap, balancing the negative saturated tail in $I_1$.  (d) Deterministic integration over the collision-partner velocity distribution and WarpX pair updates reproduce the $q^{2/3}$ BP and $q^{4/3}$ compensated diffusion-trace errors.  Bars are 95\% confidence intervals across 32 seeds (smaller than symbols where not visible).}
 \label{fig:fractional}
\end{figure*}

Previous work quantified timestep and sampling errors and developed modified angular kernels, timestep criteria, and treatments at low speed~\cite{GarciaWagner2000,Wang2008,Dimits2009,Cohen2010,Rosin2014,Kiviniemi2021,Chen2025HMMC,Angus2025,Angus2026}.  To our knowledge, these studies did not derive the nonuniform small-step contribution produced by collision-partner averaging.  We show that the inverse-cubic encounter strength and effective radial weight $u^4\,\dd u$ produce an $\Order(\Dt^{2/3})$ local-rate error whose coefficient is a weighted angular moment, and construct a nonnegative kernel that removes this leading term from the local drift rate and diffusion-tensor trace.

Consider an axisymmetric pair rotation through polar angle $\chi$ that preserves speed, set $X=1-\cos\chi$, and define
\begin{equation}
 \begin{aligned}
 M(s)&=\avg{X}, & s&=\frac{\eps}{u^3}, & \eps&=K\Dt,\\
 q&=\frac{\eps}{v_t^3}, & \tau&=\frac{Kt}{v_t^3}.
 \end{aligned}
 \label{eq:def}
\end{equation}
where $K$ is the encounter prefactor and $v_t=(2T/m)^{1/2}$; the response figures use the dimensionless time $\tau$, with one collision step equal to $\Delta\tau=q$.  Since $0\le X\le2$, one has $0\le M\le2$.  The conditional drift and the trace of the diffusion tensor depend only on $M$.  Relative to the Landau generator, their one-step rates at fixed $u$ are multiplied by $M(s)/s$, a factor that vanishes as $s\to\infty$.  Consistency of these responses with the Landau limit at fixed $u$ requires $M(s)/s\to1$ as $s\to0$.  We assume more specifically that $M(s)=s+\Order(s^r)$ with $r>5/3$.

Near $u=0$, the squared pair increment contributes $u^2$ to the trace of the diffusion tensor.  For the drift, odd symmetry removes the constant bath term: one power of $u$ comes from the pair increment and another from the linear term in the Taylor expansion of the smooth bath distribution.  Combined with the measure $u^2\,\dd u$ in three dimensions, both responses have the same effective radial weight $u^4\,\dd u$.  Their fixed-time local-rate error relative to the Landau rate has the form
\begin{align}
 \mathcal E_\eps
 &=\frac1\eps\int_0^\infty u^4
 \left[M\!\left(\frac\eps{u^3}\right)-\frac\eps{u^3}\right]
 \phi(u)\,\dd u \notag\\
 &=\eps^{2/3}\phi(0)I_1+o(\eps^{2/3}),
 \label{eq:layer}\\[-1ex]
 I_1&=\frac13\int_0^\infty[M(s)-s]s^{-8/3}\,\dd s.
 \label{eq:I1}
\end{align}
Here $\phi$ is the smooth radial factor supplied by the bath and observable, while the scaling $u=\eps^{1/3}\rho$ isolates the nearly comoving layer [Fig.~\ref{fig:fractional}(a)].  The singular encounter strength and radial response measure set the $2/3$ power, whereas the angular kernel determines only the leading coefficient through $I_1$.  More generally, with encounter strength $s=\eps/u^p$ and radial weight $u^\nu\,\dd u$, the error scales as $\eps^{(\nu+1)/p-1}$ when $\nu+1>p$ and the weighted moment exists.  A timestep-independent low-speed regularization removes this singular boundary layer and restores integer-power convergence at sufficiently small steps~\cite{Supplemental}.

All three representative kernels satisfy $M(s)/s\to1$ as $s\to0$ yet have $I_1<0$.  Nanbu is described by $M_{\rm N}=1-e^{-s}<s$, with
$I_1^{\rm N}=-(3/10)\Gamma(1/3)=-0.80368\ldots$.  The Takizuka--Abe (TA) rule has
$M_{\rm TA}=\avg{sZ^2/(1+sZ^2/2)}<s$, where $Z$ is a standard normal variate, and $I_1^{\rm TA}=-1.47678\ldots$.  The capped Bobylev--Potapenko (BP) choice $M_{\rm BP}=\min(s,2)$ matches $M=s$ throughout the full realizable interval $0\le s\le2$ and confines the defect in its first moment to the unavoidable saturation tail.  It has $I_1^{\rm BP}=-0.18899\ldots$~\cite{TakizukaAbe1977,Nanbu1997,BobylevPotapenko2013,Supplemental}.

Because bounded saturation makes the large-$s$ contribution to Eq.~\eqref{eq:I1} negative, cancelling $I_1$ requires an intermediate interval in which $M(s)>s$.  One such family, defined for $0<b\le2$, is
\begin{equation}
 M_{0,b}(s)=
 \begin{cases}
 s+\dfrac{4s^3}{b^2}\left(1-\dfrac{s}{b}\right)
 \left(1-\dfrac{3s}{4b}\right),&0\le s\le b,\\[1ex]
 b,&s>b.
 \end{cases}
 \label{eq:M0b}
\end{equation}
The family is monotone and satisfies $0\le M_{0,b}\le b\le2$, so it can be realized by a nonnegative kernel with a fixed polar angle through $\cos\chi=1-M_{0,b}$.  Direct integration gives $I_1[M_{0,b}]=0$.  We use $b=2$ because it retains the BP cap and minimizes the coefficient of the remaining $\Order(\Dt^{4/3})$ local error within this family.  For this choice, the fixed-time local errors in the drift rate and diffusion-tensor trace are reduced to $\Order(\Dt^{4/3})$ [Figs.~\ref{fig:fractional}(b) and \ref{fig:fractional}(c)]~\cite{Supplemental}.

\begin{figure*}[t]
 \includegraphics[width=\textwidth]{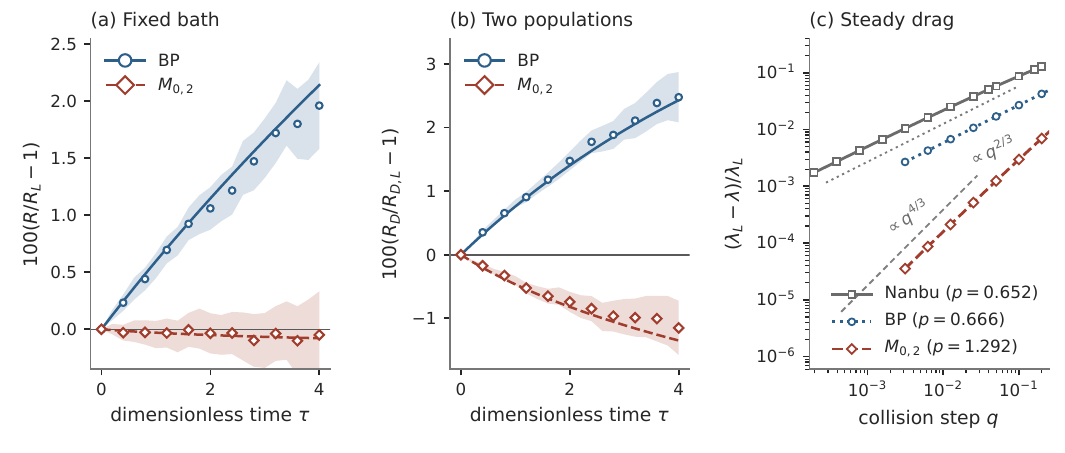}
 \caption{Propagation of the local boundary-layer error into plasma responses.  Zero denotes the Landau result, and positive values indicate slower relaxation.  (a) Tagged-particle relaxation in a fixed bath, with partner velocities resampled from the bath.  (b) Relaxation of the drift between two populations.  In (a,b), lines are finite-step operator predictions, symbols are independent $q=0.20$ particle block means, and shaded bands are pointwise 95\% intervals.  $R$ and $R_D$ denote the normalized tagged-particle and two-population drift responses, respectively; subscript $L$ denotes the Landau reference.  (c) Steady drag deficit versus $q$; exponents are fitted to the three smallest plotted points for each kernel: $1.953125\times10^{-4}\le q\le7.8125\times10^{-4}$ for Nanbu and $0.003125\le q\le0.0125$ for BP and $M_{0,2}$.}
 \label{fig:responses}
\end{figure*}

Compensation of the first moment cannot be extended to all weighted Legendre moments of a nonnegative scattering kernel.  Let
$D_\ell=1-\avg{P_\ell(\cos\chi)}$,
$\gamma_\ell=\ell(\ell+1)/2$, and
$R_\ell(X)=\gamma_\ell X-[1-P_\ell(1-X)]$.
The weighted coefficient of the $\ell$th Legendre projection of the pair-scattering angle obeys
\begin{align}
 I_\ell&=\gamma_\ell I_1-\frac13\int_0^\infty
 \avg{R_\ell(X_s)}s^{-8/3}\,\dd s,\notag\\
 I_1=0&\Longrightarrow I_\ell<0\qquad(\ell\ge2),
 \label{eq:obstruction}
\end{align}
because $R_\ell\ge0$, with strict positivity for $\ell\ge2$ at any nonzero scattering angle~\cite{Supplemental}.  These $I_\ell$ describe weighted projections of the pair-scattering angle rather than error coefficients for arbitrary macroscopic angular responses.  After partner averaging, the $Q(s)=\avg{X^2}$-dependent traceless part of the diffusion tensor vanishes at $\Order(\Dt^{2/3})$ even when $I_2<0$~\cite{Supplemental}.

Deterministic integration over the collision-partner velocity distribution isolates the weighted boundary-layer integral without sampling noise, and WarpX pair updates reproduce the predicted $q^{4/3}$ residual [Fig.~\ref{fig:fractional}(d)]~\cite{Perez2012,Vay2018,WarpXCode,Supplemental}.  A separate H\'enon Monte Carlo calculation in CMC-COSMIC follows the analytic prediction for that code across 16 encounter strengths without fitting either exponent or amplitude~\cite{Rodriguez2022,CMCCode,Supplemental}.

An evolved observable need not inherit the local rate order: exchange symmetry can cancel the leading isotropic correction in unlabeled equal-mass self-collisions, while changes in the radial shape of the velocity distribution alter subsequent drift rates.  In a fixed Maxwellian bath at $q=0.20$, $M_{0,2}$ gives a smaller integrated squared bias than BP [Fig.~\ref{fig:responses}(a)].  When both populations evolve freely, the higher radial components feed back into the drift response, reversing the sign of the signed integrated error for $M_{0,2}$ relative to BP while reducing its magnitude.  A finite-step operator constructed independently of the particle runs reproduces the resulting time-dependent deviation from Landau in both shape and amplitude [Fig.~\ref{fig:responses}(b)]~\cite{Supplemental}.

In deterministic steady-drag calculations over $0.05\le q\le0.20$, the drag coefficient lies $5.80\%$--$12.88\%$ below Landau for Nanbu and $1.70\%$--$4.24\%$ below it for BP, while $M_{0,2}$ remains within $0.70\%$.  At $q=0.20$, an independent particle calculation likewise places $M_{0,2}$ closer to Landau than BP.  Over $0.003125\le q\le0.0125$, the fitted exponents are 1.292 for $M_{0,2}$ and 0.666 for BP [Fig.~\ref{fig:responses}(c)].

The fractional order also changes how routine timestep studies should be interpreted.  If
\begin{equation}
 Y(q)=Y_L+Cq^p+o(q^p),
\end{equation}
then
\begin{equation}
 |Y(q/2)-Y_L|\simeq
 \frac{|Y(q)-Y(q/2)|}{2^p-1}.
 \label{eq:step-halving}
\end{equation}
When $p=2/3$, the error at the finer step is asymptotically 1.702 times the change between the coarse and fine steps.  In the Nanbu calculation, reducing $q$ from 0.10 to 0.05 changes the result by $2.91\%$ of the Landau value, while the finer result remains $5.80\%$ low.  Reducing a $q^{2/3}$ deterministic error by one decade requires about 31.6 times as many collision updates; over the fitted range, the corresponding factor for $M_{0,2}$ is about 6.

Exact pairwise conservation and Landau consistency at fixed speed do not determine the timestep convergence of partner-averaged observables.  With bounded pair updates and a singular encounter strength, the fractional power follows from the singularity and response measure, while a weighted angular moment fixes its coefficient.  Kernel design and timestep verification should therefore target the specific partner-averaged response, with timestep extrapolation based on its measured convergence order.

This work was supported by the National Key R\&D Program of China (No. 2025YFE03090000).

OpenAI GPT-5.6 Sol assisted with scientific review, algebraic and numerical cross-checks, and structural and language revision. The authors directed its use and independently verified all scientific claims, derivations, numerical values, and citations retained in the final manuscript.

\noindent\textit{Data availability.}  The processed data, analysis scripts, benchmark programs, and example kernels supporting this work will be made publicly available on Zenodo upon journal publication.

\bibliography{references}

\end{document}


\title{Supplemental Material for ``Fractional Timestep Errors from Collision-Partner Averaging in Conservative Pairwise Monte Carlo''}
\author{Zhengqin Zhu}
\affiliation{State Key Laboratory of Advanced Electromagnetic Technology, International Joint Research Laboratory of Magnetic Confinement Fusion and Plasma Physics, School of Electrical and Electronic Engineering, Huazhong University of Science and Technology, Wuhan 430074, China}
\author{Zhonghe Jiang}
\email{zhhjiang@hust.edu.cn}
\affiliation{State Key Laboratory of Advanced Electromagnetic Technology, International Joint Research Laboratory of Magnetic Confinement Fusion and Plasma Physics, School of Electrical and Electronic Engineering, Huazhong University of Science and Technology, Wuhan 430074, China}
\author{Wei Jiang}
\affiliation{School of Physics, Huazhong University of Science and Technology, Wuhan 430074, China}
\author{Hanlin Li}
\affiliation{State Key Laboratory of Advanced Electromagnetic Technology, International Joint Research Laboratory of Magnetic Confinement Fusion and Plasma Physics, School of Electrical and Electronic Engineering, Huazhong University of Science and Technology, Wuhan 430074, China}
\author{Shengyao Deng}
\affiliation{State Key Laboratory of Advanced Electromagnetic Technology, International Joint Research Laboratory of Magnetic Confinement Fusion and Plasma Physics, School of Electrical and Electronic Engineering, Huazhong University of Science and Technology, Wuhan 430074, China}
\author{Ziyang Wu}
\affiliation{State Key Laboratory of Advanced Electromagnetic Technology, International Joint Research Laboratory of Magnetic Confinement Fusion and Plasma Physics, School of Electrical and Electronic Engineering, Huazhong University of Science and Technology, Wuhan 430074, China}
\author{Junhui Yang}
\affiliation{State Key Laboratory of Advanced Electromagnetic Technology, International Joint Research Laboratory of Magnetic Confinement Fusion and Plasma Physics, School of Electrical and Electronic Engineering, Huazhong University of Science and Technology, Wuhan 430074, China}
\author{Xudong Zhang}
\affiliation{State Key Laboratory of Advanced Electromagnetic Technology, International Joint Research Laboratory of Magnetic Confinement Fusion and Plasma Physics, School of Electrical and Electronic Engineering, Huazhong University of Science and Technology, Wuhan 430074, China}
\author{Ya Zhang}
\email{yazhang@whut.edu.cn}
\affiliation{Department of Physics, Wuhan University of Technology, Wuhan 430070, China}
\maketitle

\section{Local boundary-layer mechanism and coefficients}
\label{S:sec:boundary}

\subsection{Notation, scope, and order of limits}

The analysis uses the nonrelativistic encounter parameter $s=K\Dt/u^3$.  The collision-partner average is taken before the $\Dt\to0$ limit, at fixed time.  A timestep-independent cutoff instead changes the small-step asymptotics and produces an eventual crossover to integer powers, as discussed in Sec.~\ref{S:sec:prior-order}.

BP denotes the capped Bobylev--Potapenko fixed-polar-angle reference, and $M_{0,2}$ denotes the $b=2$ compensated kernel used in the physical benchmarks.

\subsection{Generic boundary-layer lemma and three-dimensional rate theorem}
Let $\bm u=\bm v-\bm v_b$ be the relative velocity.  A speed-preserving axisymmetric rotation changes its direction through polar angle $\chi$ and a uniform azimuth.  Define
\begin{align}
 M(s)&=\avg{1-\cos\chi},
 &Q(s)&=\avg{(1-\cos\chi)^2},\notag\\
 s&=K\Dt/u^3.
 \label{S:eq:MQ}
\end{align}
For the thermal normalization used in the figures and particle tests,
\begin{equation}
 v_t=(2T/m)^{1/2},\qquad q=K\Dt/v_t^3,
 \qquad s=q(v_t/u)^3.
 \label{S:eq:qdef}
\end{equation}
For an elastic pair with test mass $m_a$ and partner mass $m_b$, the test-particle velocity receives $\eta=m_b/(m_a+m_b)$ of the relative-velocity change, while the companion receives the complementary fraction with the opposite sign.  Angular averaging gives
\begin{align}
 \avg{\Delta v_i}_{\bm u}&=-\eta M(s)u_i,
 \label{S:eq:pair-first}\\
 \avg{\Delta v_i\Delta v_j}_{\bm u}
 &=\eta^2u^2(\delta_{ij}-\hat u_i\hat u_j)M(s)
 \notag\\
 &\quad-\frac{\eta^2u^2}{2}
 (\delta_{ij}-3\hat u_i\hat u_j)Q(s),
 \label{S:eq:pair-second}\\
 \Tr\avg{\Delta\bm v\Delta\bm v}_{\bm u}&=2\eta^2u^2M(s).
 \label{S:eq:pair-trace}
\end{align}
Thus, for any mass ratio, the conditional drift and diffusion-tensor trace depend on the angular kernel only through $M$, with the masses entering through $\eta$ and $\eta^2$.  The full diffusion tensor still depends on $Q$.  Here $f_b$ is normalized to unity, $\int f_b(\bm v_b)\,\dd^3v_b=1$; the physical partner density $n_b$ is included in $K_{ab}$.  We use the finite-step Kramers--Moyal convention
\begin{equation}
 A_{i,\Dt}(\bm v)=\frac{\avg{\Delta v_i}_{\bm v}}{\Dt},
 \qquad
 B_{ij,\Dt}(\bm v)=\frac{\avg{\Delta v_i\Delta v_j}_{\bm v}}{\Dt},
 \label{S:eq:KM-definition}
\end{equation}
where the average includes the scattering angle and the partner distribution at fixed test-particle velocity $\bm v$.  The resulting rates are
\begin{align}
 A_{i,\Dt}(\bm v)
 &=-\frac{\eta}{\Dt}\int_{\RR^3}f_b(\bm v-\bm u)
 M(K\Dt/u^3)u_i\,\dd^3u,
 \label{S:eq:A-rate}\\
 \Tr B_\Dt(\bm v)
 &=\frac{2\eta^2}{\Dt}\int_{\RR^3}f_b(\bm v-\bm u)
 u^2M(K\Dt/u^3)\,\dd^3u.
 \label{S:eq:T-rate}
\end{align}
The Landau rates at fixed Coulomb logarithm follow by replacing $M(s)$ with $s$.

\begin{lemma}[Radial boundary-layer asymptotic]
\label{S:lem:generic}
Let $p>0$, $\nu+1>p$, and let $\phi\in C([0,\infty))\cap L^\infty([0,\infty))$.  Suppose $M$ is measurable, globally bounded, and
\begin{equation}
 M(s)-s=\Order(s^r),\qquad s\to0,
 \qquad r>\frac{\nu+1}{p}.
\end{equation}
Then
\begin{align}
 \mathcal E_\eps
 &\equiv\frac1\eps\int_0^\infty u^\nu
 [M(\eps u^{-p})-\eps u^{-p}]\phi(u)\,\dd u
 \notag\\
 &=\eps^{(\nu+1)/p-1}\phi(0)I_{\nu,p}[M]
 +o\!\left(\eps^{(\nu+1)/p-1}\right),
 \label{S:eq:generic-result}
\end{align}
where
\begin{equation}
 I_{\nu,p}[M]=\frac1p\int_0^\infty[M(s)-s]
 s^{-1-(\nu+1)/p}\,\dd s.
 \label{S:eq:generic-Mellin}
\end{equation}
\end{lemma}

\begin{proof}
Set $u=\eps^{1/p}\rho$.  The rescaled integrand is $\rho^\nu[M(\rho^{-p})-\rho^{-p}]\phi(\eps^{1/p}\rho)$.  At $\rho\to0$, the boundedness of $M$ gives a majorant proportional to $\rho^\nu+\rho^{\nu-p}$, integrable because $\nu+1>p$.  At $\rho\to\infty$, the small-$s$ assumption gives a majorant proportional to $\rho^{\nu-pr}$, integrable because $pr>\nu+1$.  Dominated convergence proves Eq.~\eqref{S:eq:generic-result}; $s=\rho^{-p}$ gives Eq.~\eqref{S:eq:generic-Mellin}.
\end{proof}

For the drift component and diffusion-tensor trace, the radial measure and local tensor factors give $\nu=4$, while Coulomb scaling gives $p=3$.  The rate exponent is therefore $2/3$.

\begin{theorem}[Three-dimensional local rate error]
\label{S:thm:leading}
Let $f_b\in L^1(\RR^3)\cap C^2(\RR^3)$, with $f_b$ and its first two derivatives bounded.  Let $M$ be bounded and satisfy $M(s)-s=\Order(s^r)$ with $r>5/3$.  Define the leading boundary-layer coefficient, a Mellin moment, by
\begin{equation}
 I_1=\frac13\int_0^\infty[M(s)-s]s^{-8/3}\,\dd s.
\end{equation}
Then, as $\Dt\to0^+$,
\begin{align}
 A_{i,\Dt}-A_{i,0}
 &=\eta\frac{4\pi}{3}K^{5/3}\Dt^{2/3}I_1
 \partial_i f_b+o(\Dt^{2/3}),
 \label{S:eq:A-leading}\\
 \Tr B_\Dt-\Tr B_0
 &=8\pi\eta^2K^{5/3}\Dt^{2/3}I_1 f_b
 +o(\Dt^{2/3}).
 \label{S:eq:T-leading}
\end{align}
If, in addition, $Q$ is bounded and $Q(s)=\Order(s^2)$ as $s\to0$, the leading diffusion-tensor error is isotropic:
\begin{equation}
 B_{ij,\Dt}-B_{ij,0}
 =\eta^2\frac{8\pi}{3}K^{5/3}\Dt^{2/3}I_1
 f_b\delta_{ij}+o(\Dt^{2/3}).
 \label{S:eq:B-leading}
\end{equation}
\end{theorem}

\begin{proof}
Let $u_\Delta=(K\Dt)^{1/3}$ and scale $\bm u=u_\Delta\bm\zeta$.  For the drift, odd symmetry permits subtraction of the constant bath term.  The first-order Taylor quotient satisfies
\begin{equation*}
 \frac{f_b(\bm v-u_\Delta\bm\zeta)-f_b(\bm v)}{u_\Delta}
 \to-\zeta_j\partial_j f_b(\bm v).
\end{equation*}
After division by $u_\Delta^5/\Dt$, the radial majorant is $\rho^4|M(\rho^{-3})-\rho^{-3}|$, while $\int n_i n_j\,\dd\Omega=(4\pi/3)\delta_{ij}$; together these give Eq.~\eqref{S:eq:A-leading}.

The trace follows from the same scaling.  Boundedness of $f_b$ supplies domination, continuity gives $f_b(\bm v-u_\Delta\bm\zeta)\to f_b(\bm v)$, and the angular integral is $4\pi$, yielding Eq.~\eqref{S:eq:T-leading}.

For the $M$ part of Eq.~\eqref{S:eq:pair-second},
\begin{equation*}
 \int(\delta_{ij}-n_i n_j)\,\dd\Omega=\frac{8\pi}{3}\delta_{ij}.
\end{equation*}
In the $Q$ term, the constant and linear Taylor contributions vanish after angular integration against $\delta_{ij}-3n_i n_j$.  The remaining angular average is $\Order(u_\Delta^2\rho^2)$ for bounded $u_\Delta\rho$, while boundedness controls the complementary region.  Together with $Q(\rho^{-3})=\Order(\rho^{-6})$ as $\rho\to\infty$, this makes the normalized $Q$-contribution vanish as $u_\Delta\to0$.  Hence the $Q$ term is $o(u_\Delta^5/\Dt)$, giving Eq.~\eqref{S:eq:B-leading}.
\end{proof}

The theorem concerns rates that are local in velocity and evaluated at a fixed time.  In an unlabeled equal-mass self-collision sum, symmetry can cancel the leading isotropic forward correction.  Tagged populations and unequal distributions need not share this cancellation, while traceless tensor modes are governed by their own angular projections.

\subsection{Local boundary-layer coefficients for standard kernels}
\label{S:sec:nanbu}

For the standard cumulative-scattering construction~\cite{Nanbu1997,Wang2008}, the polar cosine $\mu=\cos\chi$ has density
\begin{equation}
 p_{\rm N}(\mu\mid s)=\frac{A}{2\sinh A}e^{A\mu},
 \qquad -1\le\mu\le1,
 \label{S:eq:nanbu-density}
\end{equation}
where the Langevin parameter is fixed by
\begin{equation}
 \coth A-\frac1A=e^{-s}.
 \label{S:eq:nanbu-A}
\end{equation}
Consequently $\avg{\cos\chi}=e^{-s}$ and the first transport moment is
\begin{equation}
 M_{\rm N}(s)=1-e^{-s}=s-\frac{s^2}{2}+\Order(s^3).
 \label{S:eq:nanbu-M}
\end{equation}
For fixed $u$, its first angular multiplier composes exactly, $[1-M_{\rm N}(s/n)]^n=e^{-s}$.  The momentum response at fixed $u$ is therefore invariant under step subdivision, a stronger statement than small-$s$ Landau consistency.  This helps explain why Ref.~\cite{Nanbu1997} reported indistinguishable fixed-field results for normalized steps $0.01$--$1$.  Sampling moving partner velocities instead averages a distribution of strengths $s=K\Dt/u^3$ that reaches the finite-angle regime and produces the fractional boundary-layer defect.  Its leading coefficient can be evaluated analytically:
\begin{align}
 I_1^{\rm N}
 &=\frac13\int_0^\infty(1-e^{-s}-s)s^{-8/3}\,\dd s\notag\\
 &=-\frac3{10}\Gamma\!\left(\frac13\right)
 =-0.803682.
 \label{S:eq:nanbu-I1}
\end{align}
For the standard Takizuka--Abe (TA) law, write
\begin{equation}
 \delta=\tan(\chi/2)=\sqrt{s/2}\,Z,
 \qquad Z\sim\mathcal N(0,1),
 \label{S:eq:TA-angle}
\end{equation}
so that
\begin{equation}
 M_{\rm TA}(s)
 =\avg{\frac{sZ^2}{1+sZ^2/2}}
 =s-\frac32s^2+\Order(s^3).
 \label{S:eq:TA-transfer}
\end{equation}
The representations $M_{\rm N}=1-e^{-s}$ and Eq.~\eqref{S:eq:TA-transfer} give
\begin{equation}
 0<M_{\rm N}(s)<s,
 \qquad
 0<M_{\rm TA}(s)<s
 \quad(s>0).
 \label{S:eq:one-sided-classical}
\end{equation}
Thus both classical kernels underestimate the first transport moment at every finite encounter parameter.  For TA, Tonelli's theorem applied to the nonnegative deficit gives
\begin{align}
 I_1^{\rm TA}
 &=-\frac16\avg{Z^4\int_0^\infty
 \frac{s^{-2/3}}{1+sZ^2/2}\,\dd s}\notag\\
 &=-\frac{4\sqrt\pi}{3\sqrt3}\Gamma\!\left(\frac{13}{6}\right)
 =-1.47678.
 \label{S:eq:TA-I1}
\end{align}
Because $0\le M\le2$, the BP choice $M_{\rm BP}=\min(s,2)$ matches $M=s$ throughout the full interval in which that linear moment is realizable, $0\le s\le2$, and introduces a first-moment defect only where saturation is unavoidable.  Its coefficient is $I_1^{\rm BP}=-(3/10)2^{-2/3}=-0.188988$.  The magnitudes of the exact local $q^{2/3}$ coefficients are therefore larger than the BP value by factors $4.253$ for Nanbu and $7.814$ for TA.

\subsection{Nonnegative compensation and the next-order $\Order(\Dt^{4/3})$ remainder}
\label{S:sec:compensation}
For $0<b\le2$, define
\begin{equation}
 M_{0,b}(s)=
 \begin{cases}
 s+\dfrac{4s^3}{b^2}\left(1-\dfrac sb\right)
 \left(1-\dfrac{3s}{4b}\right),&0\le s\le b,\\[1ex]
 b,&s>b.
 \end{cases}
 \label{S:eq:M0b}
\end{equation}
With $x=s/b$,
\begin{align}
 b-M_{0,b}(s)&=b(1-x)^3(3x^2+2x+1)\ge0,\\
 M'_{0,b}(s)&=(1-x)^2(15x^2+2x+1)\ge0.
\end{align}
Hence $0\le M_{0,b}\le b\le2$, so $\cos\chi=1-M_{0,b}$ defines a realizable fixed-polar-angle probability kernel.  The positive intermediate-$s$ deviation $M_{0,b}(s)-s$ and the negative saturated tail balance exactly:
\begin{equation}
 I_1[M_{0,b}]=0.
 \label{S:eq:I1zero}
\end{equation}
The next weighted moment is
\begin{align}
 J_1[M]&\equiv\frac13\int_0^\infty
 [M(s)-s]s^{-10/3}\,\dd s,\notag\\
 J_1[M_{0,b}]&=\frac{243}{280}b^{-4/3}.
 \label{S:eq:J1}
\end{align}
Within this family, $M_{0,2}$ retains the BP cap $M\le2$ and minimizes $J_1$, which controls the next-order local errors in the drift and diffusion-tensor trace.  The implementation, fixed-bath, and coupled-drag tests therefore use $M_{0,2}$.

\paragraph{Composition under subcycling.}
The condition $I_1[M]=0$ applies to the effective first transport moment of the complete collision update.  If the same collision pair is advanced through $N$ successive, conditionally independent axisymmetric subrotations, each with strength $s/N$, the first angular multiplier composes, giving
\begin{equation}
 M^{[N]}(s)=1-\left[1-M(s/N)\right]^N.
 \label{S:eq:subcycling-effective}
\end{equation}
Hence $I_1[M]=0$ does not in general imply $I_1[M^{[N]}]=0$.  Compensation must therefore be assessed for the composed update actually used by an implementation.  If partners are re-paired between substeps, the effective operator is different and must be analyzed separately.

\begin{theorem}[Next-order local rate]
\label{S:thm:next}
Assume the hypotheses of Theorem~\ref{S:thm:leading}, strengthened to $M(s)-s=\Order(s^r)$ with $r>7/3$ and $f_b\in C^4$ with bounded derivatives through order four, and suppose $I_1=0$.  Then
\begin{align}
 A_{i,\Dt}-A_{i,0}
 &=\eta\frac{2\pi}{15}K^{7/3}\Dt^{4/3}J_1
 \partial_i\nabla^2 f_b+o(\Dt^{4/3}),\\
 \Tr B_\Dt-\Tr B_0
 &=\eta^2\frac{4\pi}{3}K^{7/3}\Dt^{4/3}J_1
 \nabla^2 f_b+o(\Dt^{4/3}).
\end{align}
\end{theorem}

\begin{proof}
Choose a fixed $u_0>0$ and split the partner integral into $u<u_0$ and $u\ge u_0$.  In the outer region, $s=K\Dt/u^3$ is uniformly small and
\begin{equation}
 |M(s)-s|\le C s^r,
\end{equation}
so the contribution after division by the timestep is $\Order(\Dt^{r-1})=o(\Dt^{4/3})$ because $r>7/3$.

In the inner region set $u=u_\Delta\rho$, with $u_\Delta=(K\Dt)^{1/3}$.  For the drift, the constant Taylor term is odd, the linear term is proportional to $I_1$, and the quadratic term has odd angular parity; with $I_1=0$, the cubic term is therefore the first surviving contribution.  For the trace, the constant term vanishes with $I_1$, the linear term is odd, and the quadratic term is the first surviving contribution.  Both surviving terms scale as
\begin{equation*}
 \frac{u_\Delta^7}{\Dt}=K^{7/3}\Dt^{4/3}
\end{equation*}
and have the common radial factor $\rho^6|M(\rho^{-3})-\rho^{-3}|$.  This factor is integrable: the boundedness of $M$ gives $\Order(\rho^3)$ as $\rho\to0$, while the small-$s$ assumption gives $\Order(\rho^{6-3r})$ as $\rho\to\infty$, which is integrable precisely when $r>7/3$.

The rescaled inner interval ends at $R_\Delta=u_0/u_\Delta$.  Its omitted tails satisfy
\begin{align*}
 \Dt^{2/3}\int_{R_\Delta}^{\infty}\rho^{4-3r}\,\dd\rho
 &=\Order(\Dt^{r-1}),\\
 \Dt^{4/3}\int_{R_\Delta}^{\infty}\rho^{6-3r}\,\dd\rho
 &=\Order(\Dt^{r-1}).
\end{align*}
Since $r>7/3$, both are $o(\Dt^{4/3})$.  Thus the truncated lower-order coefficient may be replaced by $I_1=0$, and the surviving coefficient by the full moment $J_1$.

Taylor's theorem gives a drift remainder bounded by $Cu_\Delta^4\rho^4$ after the cubic term and a trace remainder bounded by $Cu_\Delta^3\rho^3$ after the quadratic term.  Since $u_\Delta\rho\le u_0$ in the inner region, the normalized remainders are dominated by the same integrable radial factor and vanish pointwise as $u_\Delta\to0$.  Dominated convergence therefore yields the inner limit, while $s=\rho^{-3}$ identifies the surviving radial integral with $J_1$.

Finally,
\begin{equation*}
 \int n_i n_jn_kn_l\,\dd\Omega
 =\frac{4\pi}{15}
 (\delta_{ij}\delta_{kl}+\delta_{ik}\delta_{jl}+\delta_{il}\delta_{jk})
\end{equation*}
and $\int n_i n_j\,\dd\Omega = (4\pi/3)\delta_{ij}$ give the stated drift and trace coefficients.
\end{proof}

The cancellation is an integrated property of the local drift and diffusion-tensor trace.  Anisotropic tensor responses and coupled state evolution require separate moment conditions and dynamical analysis.

\subsection{Order estimates and regularized encounter strengths}
\label{S:sec:prior-order}

Previous finite-particle studies reported approximately half-order timestep convergence for evolved temperature-anisotropy observables at fixed particle number, with statistical fluctuations analyzed separately~\cite{Wang2008}.  For the local rates considered here, the conditional expectation at every fixed relative speed has an $\Order(\Dt)$ error, but the region $u=\Order(\Dt^{1/3})$ retains finite encounter strength.  Integration over this shrinking low-speed region produces the deterministic $\Order(\Dt^{2/3})$ rate error.

\paragraph{Timestep-independent regularization.}
\label{S:sec:regularization}
A timestep-independent low-speed regularization removes the singular boundary-layer asymptotic at sufficiently small timesteps.  Let $s=\eps\Lambda_c(u)$ with $0\le\Lambda_c\le\|\Lambda_c\|_\infty$, where $c$ is timestep independent.  If $M(s)=s+m_2s^2+\Order(s^3)$ and the weighted moments exist, the uniform bound $s=\Order(\eps)$ permits termwise expansion:
\begin{align}
 &\frac1\eps\int_0^\infty u^\nu
 [M(\eps\Lambda_c)-\eps\Lambda_c]\phi(u)\,\dd u\notag\\
 &\qquad=m_2\eps\int_0^\infty
 u^\nu\Lambda_c(u)^2\phi(u)\,\dd u+\Order(\eps^2).
\end{align}
Thus every fixed cutoff restores an integer-power expansion.  As the cutoff is reduced, the growing coefficients produce a crossover from the uncapped fractional-power regime to the regularized integer-power limit.

\subsection{Boundary-layer diagnostics and cutoff crossover}
\begin{figure*}[t]
\centering
\includegraphics[width=\textwidth]{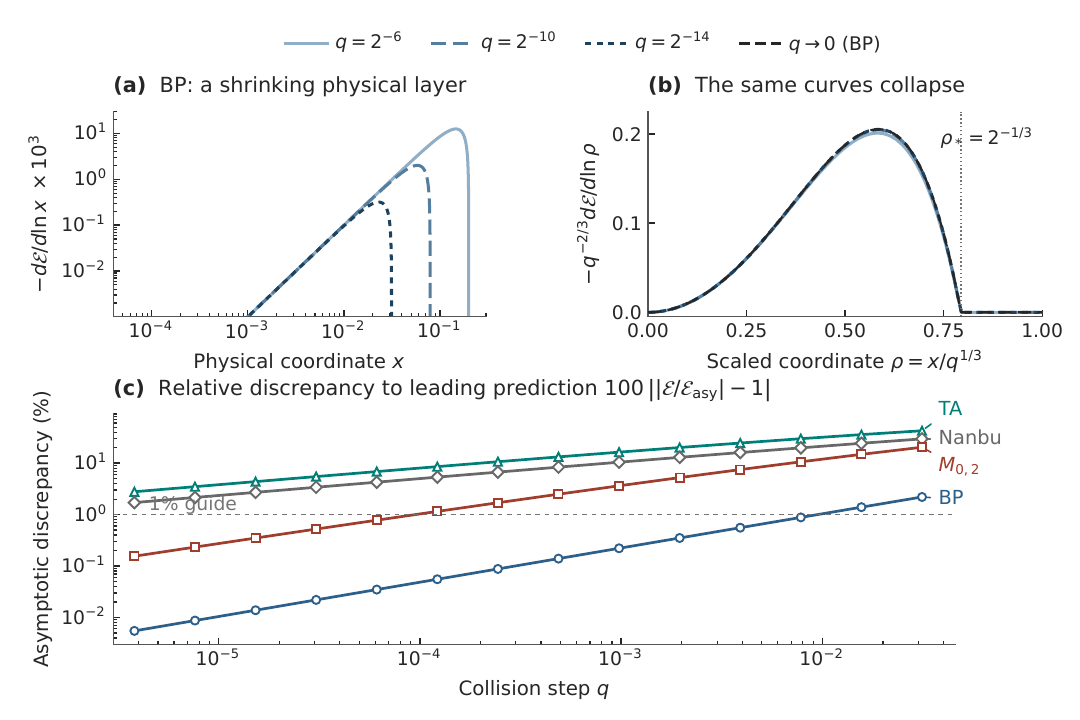}
\caption{Local boundary-layer diagnostics from deterministic quadrature. (a) BP error contribution per logarithmic interval of $x=u/v_t$; vertical lines mark $x=(q/2)^{1/3}$. (b) Rescaled error integrand $\rho^5[M(\rho^{-3})-\rho^{-3}]e^{-q^{2/3}\rho^2}$ with $\rho=x/q^{1/3}$; the vertical line marks $s=2$. (c) Percentage discrepancy between the quadrature error and the leading predictions $|I_1|q^{2/3}$ for Nanbu, TA, and BP and $J_1q^{4/3}$ for $M_{0,2}$. The dashed line marks 1\%.}
\label{S:fig:diagnostic}
\end{figure*}

\begin{figure*}[t]
\centering
\includegraphics[width=\textwidth]{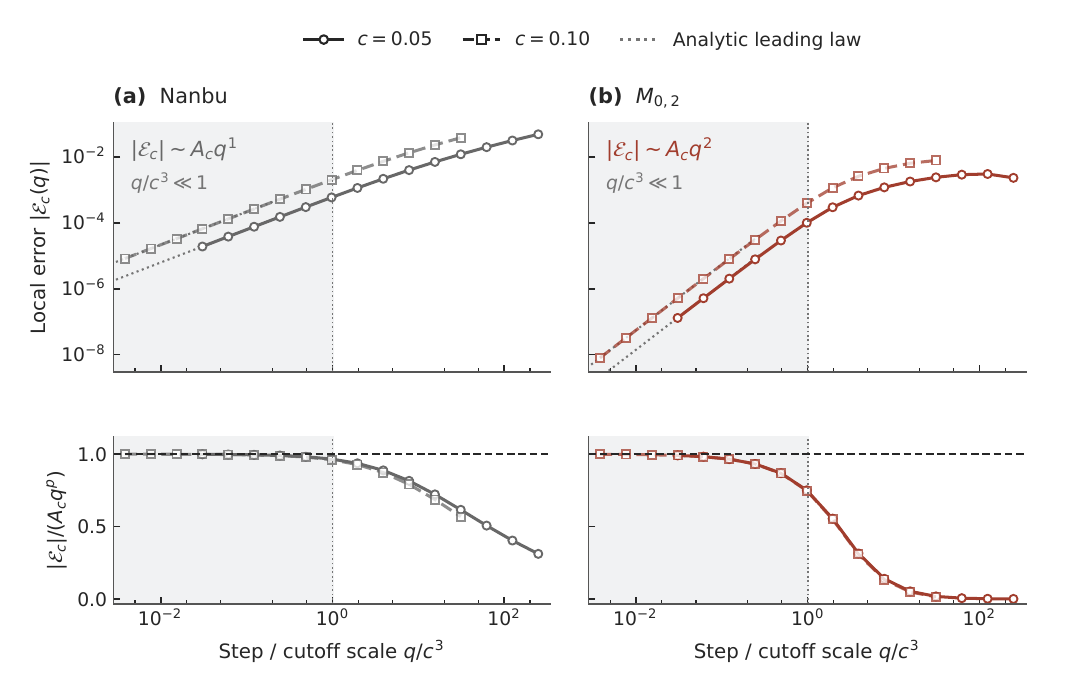}
\caption{Recovery of integer-order timestep convergence at fixed cutoff for (a) Nanbu and (b) $M_{0,2}$. Errors for $\Lambda_c(x)=(x^2+c^2)^{-3/2}$ are measured relative to the corresponding continuous rate. Shading marks $q/c^3<1$; dotted lines show the analytic small-step limits, proportional to $q$ and $q^2$, respectively.}
\label{S:fig:cutoff}
\end{figure*}

The local theorem predicts an amplitude as well as a slope.  Figure~\ref{S:fig:diagnostic} resolves the error density in scaled speed and compares integrals over the collision-partner velocity distribution with their analytic leading predictions. Figure~\ref{S:fig:cutoff} uses the continuous rate of each regularized model as the fixed-cutoff reference.

\section{Angular realizability and limits of compensation}
\label{S:sec:positivity}

For each encounter parameter $s$, let $X_s=1-\cos\chi\in[0,2]$ and define
\begin{align}
 D_\ell(s)&=1-\avg{P_\ell(\cos\chi)},
 &\gamma_\ell&=\frac{\ell(\ell+1)}2,\notag\\
 I_\ell&=\frac13\int_0^\infty
 [D_\ell(s)-\gamma_\ell s]s^{-8/3}\,\dd s.
 \label{S:eq:Il}
\end{align}
The first mode satisfies $D_1=M$, so $I_1$ is precisely the coefficient cancelled by $M_{0,2}$.  Higher weighted Legendre moments probe different nonlinear functions of the scattering angle.

\begin{theorem}[Positivity constraint on weighted Legendre moments]
\label{S:thm:allmode}
Assume the integrals defining $I_\ell$ exist and that $\Pr(X_s>0)>0$ on a set of encounter strengths $s$ of positive measure.  Set
\begin{equation}
 R_\ell(X)=\gamma_\ell X-[1-P_\ell(1-X)].
\end{equation}
Then $R_\ell(X)\ge0$ on $[0,2]$, with strict inequality for $\ell\ge2$ and $X>0$, and
\begin{equation}
 I_\ell=\gamma_\ell I_1-\frac13\int_0^\infty
 \avg{R_\ell(X_s)}s^{-8/3}\,\dd s.
 \label{S:eq:allmodeidentity}
\end{equation}
Consequently,
\begin{equation}
 I_1=0\quad\Longrightarrow\quad I_\ell<0
 \qquad(\ell\ge2).
 \label{S:eq:allmodeno}
\end{equation}
\end{theorem}

\begin{proof}
The derivative identity
\begin{equation}
 P_\ell'(x)=\sum_{\substack{0\le k\le\ell-1\\ \ell-k\;\mathrm{odd}}}(2k+1)P_k(x),
\end{equation}
together with $|P_k(x)|\le1$ and $\sum_{\substack{0\le k\le\ell-1\\ \ell-k\;\mathrm{odd}}}(2k+1)=\gamma_\ell$, implies $P_\ell'(x)\le\gamma_\ell$.  Therefore
\begin{equation}
 1-P_\ell(x)=\int_x^1P_\ell'(t)\,\dd t\le\gamma_\ell(1-x).
\end{equation}
For $\ell\ge2$ and $x<1$, the inequality is strict because equality on $[x,1]$ would require the nonconstant polynomial $P_\ell'$ to equal $\gamma_\ell$ throughout that interval.  Setting $x=1-X$ proves the stated sign of $R_\ell$.

Since $D_\ell=\gamma_\ell M-\avg{R_\ell}$, integration gives Eq.~\eqref{S:eq:allmodeidentity}.  For $\ell\ge2$, the assumed nontrivial scattering implies $\avg{R_\ell(X_s)}>0$ on a set of $s$ of positive measure.  The integral term is therefore strictly positive, so $I_1=0$ implies $I_\ell<0$.
\end{proof}

For $\ell=2$, writing $Q(s)=\avg{X_s^2}$ gives
\begin{equation}
 I_2=3I_1-\frac12\int_0^\infty Q(s)s^{-8/3}\,\dd s.
 \label{S:eq:I2Q}
\end{equation}
At fixed $M=\avg{X}$, Jensen's inequality gives $Q\ge M^2$, with equality for a fixed-polar-angle kernel.  Thus, whenever collisions produce nonzero deflections, setting $I_1=0$ cannot eliminate the weighted quadrupole moment: even for the most favorable fixed-polar-angle kernel, $I_2$ remains strictly negative.

The coefficients $I_\ell$ characterize weighted Legendre moments of the pair-scattering kernel before averaging over partner velocities; they are not, by themselves, leading-error coefficients of arbitrary macroscopic angular responses.  In particular, although $I_2<0$ when $I_1=0$, the $Q$-dependent traceless contribution to $B_{ij,\Dt}$ is $o(\Dt^{2/3})$ after partner averaging, whereas the $\Order(\Dt^{2/3})$ error of the full diffusion tensor is proportional only to $I_1$ [Eq.~\eqref{S:eq:B-leading}].

\section{Response dynamics and finite-step consequences}
\label{S:sec:responses}

The cancellation is derived for local rates, whereas finite-time observables also reflect state evolution and coupling among radial modes.  The equal-mass dimensionless response calculations use $m=T=1$, with velocities measured in units of $(T/m)^{1/2}$, so that $v_t=\sqrt{2}$.  We use $\tau=Kt/v_t^3$ for time, with one collision step equal to $\Delta\tau=q$.  The thermal speed entering $q$ is based on the fixed reference (initial or target) temperature.  The operator calculations are linearized at Maxwell equilibrium, and the particle benchmarks evaluate the central odd response at the stated finite drift amplitudes.  Their comparison tests the linearized prediction over these weak perturbations.  The $q=0.20$ comparisons use independent simulations.

\subsection{Finite-step propagator}
\label{S:sec:dynamic-propagator}

Let $P_\mu(q)$ and $P_L(q)$ denote the one-step backward Markov operators for the candidate kernel and the Landau reference, respectively.  For every integer $N\ge1$,
\begin{equation}
 P_\mu^{N}-P_L^{N}
 =\sum_{k=0}^{N-1}P_\mu^{N-1-k}(P_\mu-P_L)P_L^k.
 \label{S:eq:telescope-new}
\end{equation}
A one-step comparison probes $(P_\mu-P_L)\psi$, whereas Eq.~\eqref{S:eq:telescope-new} shows that after $N$ steps the defect acts on every evolved observable $P_L^k\psi$.  For the $\ell=1$ drift observable used below, these evolved observables contain a radial hierarchy at fixed angular momentum.  We resolve that hierarchy in the orthonormal basis
\begin{equation}
 \phi_n(\bm v)=\mathcal N_n^{-1/2}v_z
 L_n^{(3/2)}\!\left(\frac{v^2}{2T}\right),
 \qquad n=0,\ldots,N_r-1,
 \label{S:eq:l1basis}
\end{equation}
where $\mathcal N_n$ is the Maxwellian norm.  The leading coordinate represents the group drift, while the higher coordinates describe radial deformation of the $\ell=1$ response.

\subsection{Tagged-particle relaxation in a fixed Maxwellian bath}
\label{S:sec:free-relaxation}

A direct benchmark isolates collision-partner averaging in an unforced tagged-particle relaxation.  A tagged Maxwellian population with drift $U=0.05(T/m)^{1/2}=0.0354v_t$ relaxes in a Maxwellian bath whose distribution is held fixed, while partner velocities are repeatedly sampled from it.  Thus the benchmark retains the partner average and isolates the fixed-bath response.  Positive and negative drift copies use common initial thermal samples, bath draws, pairings, and azimuthal random streams.  The tagged population evolves freely under collisions.  The normalized response is
\begin{equation}
 R(\tau)=\frac{D_+(\tau)-D_-(\tau)}{2U},
 \qquad R(0)=1,
 \label{S:eq:free-response}
\end{equation}
where $D_\pm$ denotes the tagged-population mean velocity along the drift.  The Landau reference is
\begin{equation}
 R_L(\tau)=\bm e_0^{\mathsf T}e^{\tau L_1}\bm e_0,
 \label{S:eq:free-landau}
\end{equation}
and the finite-step prediction is $\bm e_0^{\mathsf T}[K_\mu^{\rm bath}(q)]^{N_\tau}\bm e_0$ at step count $N_\tau=\tau/q$.  Here $L_1$ and $K_\mu^{\rm bath}(q)$ are the continuous and finite-step fixed-bath operators projected onto Eq.~\eqref{S:eq:l1basis}.

We evaluate this response at $q=0.20$ over $0.2\le\tau\le4$ using 64 paired blocks with 65536 tagged particles per kernel.  BP and $M_{0,2}$ share random streams within each block.  For block $b$, let $d_{\mu,b}(\tau)=R_{\mu,b}(\tau)-R_L(\tau)$.  An unbiased U-statistic for the integrated squared bias is
\begin{equation}
 J_U(\mu)=\int_{0.2}^{4}
 \frac{\left[\sum_b d_{\mu,b}(\tau)\right]^2-\sum_b d_{\mu,b}(\tau)^2}
 {B(B-1)}\,\dd\tau.
 \label{S:eq:free-Ustat}
\end{equation}
Paired delete-one-block jackknife intervals quantify the block uncertainty.  The paired calculation gives
\begin{align}
 J_U(M_{0,2})-J_U(M_{\rm BP})
 &=-2.832\times10^{-4},\notag\\
 95\%\ {\rm CI}
 &=[-3.708,-1.957]\times10^{-4}.
\end{align}
Thus $M_{0,2}$ has the smaller integrated squared bias.  The finite-step operator predicts an integrated BP-minus-$M_{0,2}$ correction $A_{\rm op}=0.03358$, while the particle correction is $0.03178$; their residual is $-0.001805$ with 95\% interval $[-0.004092,0.000483]$.  Figure~\ref{S:fig:certificates}(a) resolves the correction in time; Table~\ref{S:tab:response-tests} summarizes the integrated tests.

\subsection{Free relaxation of two evolving populations}
\label{S:sec:dynamic-free-decay}

For two equal-density, equal-mass populations, set $\Delta\phi_n=\phi_n(\bm v)-\phi_n(\bm w)$.  The antisymmetric finite-step radial matrix is
\begin{equation}
 K_{nm}^{\mu}(q)=\frac12
 \avg{\Delta\phi_n'\,\Delta\phi_m}_{F_MF_M,\mu}.
 \label{S:eq:dynamicK}
\end{equation}
Updating both particles incorporates mutual recoil, field-particle feedback, and total-momentum conservation.  Detailed balance at Maxwell equilibrium makes $K^\mu$ symmetric in this normalized basis, and the continuous reference is the linearized Landau generator $L_{1,-}$.  Direct sampling of the C++ pair update reconstructs Eq.~\eqref{S:eq:dynamicK}: the matrix elements agree with deterministic quadrature within three estimated standard errors, the sampled antisymmetric part is compatible with zero, and $(K_\mu-I)/q\to L_{1,-}$ as $q\to0$.  For the $\ell=1$ momentum response, setting $I_1=0$ removes the leading boundary-layer error from this matrix response.

The two populations are initialized with opposite drifts.  For the positive copy,
\begin{align}
 f_a(\bm v,0)&=F_M(\bm v-\tfrac12D_0\bm e_z),\notag\\
 f_b(\bm v,0)&=F_M(\bm v+\tfrac12D_0\bm e_z).
 \label{S:eq:dynamic-free-init}
\end{align}
The negative copy reverses both signs.  We use $D_0/v_t=0.05$.  Cross-population collisions drive the free evolution, including mutual recoil and the associated change in both velocity distributions.  Both particles in every pair are updated, so total momentum and energy are conserved pairwise and remain constant to roundoff throughout the numerical evolution.  The normalized odd response is
\begin{equation}
 \begin{aligned}
 R_D(\tau)&=\frac{[U_a-U_b]_+(\tau)-[U_a-U_b]_-(\tau)}{2D_0},\\
 R_D(0)&=1.
 \end{aligned}
 \label{S:eq:dynamic-free-response}
\end{equation}
The continuous reference is
\begin{equation}
 R_{D,L}(\tau)=\bm e_0^{\mathsf T}e^{\tau L_{1,-}}\bm e_0,
 \label{S:eq:dynamic-free-landau}
\end{equation}
and the finite-step predictions are $\bm e_0^{\mathsf T}K_\mu(q)^{N_\tau}\bm e_0$ with the full antisymmetric radial matrices in Eq.~\eqref{S:eq:dynamicK}.

We evaluate the freely evolving response at $q=0.20$ through $\tau=4$ using 512 paired blocks with 131072 particles per population and per sign.  BP and $M_{0,2}$ share random streams within each block.  Define
\begin{align}
 \Delta_{\rm sep}&=\int_{0.2}^{4}(R_{\rm BP}-R_{0,2})\,\dd\tau,\notag\\
 \Delta_{\rm mid}&=\int_{0.2}^{4}\left[\frac{R_{\rm BP}+R_{0,2}}2-R_{D,L}\right]\dd\tau.
 \label{S:eq:free-contrasts}
\end{align}
The estimates are
\begin{align}
 \Delta_{\rm sep}&=0.04546,
 &L_{\rm FWER}&=0.04308,\notag\\
 \Delta_{\rm mid}&=0.007733,
 &L_{\rm FWER}&=0.005477,
\end{align}
where both one-sided familywise lower bounds are positive.  Writing $\mathcal B_k=\int_{0.2}^{4}(R_k-R_{D,L})\,\dd\tau$ gives $\mathcal B_{\rm BP}^2-\mathcal B_{0,2}^2=2\Delta_{\rm sep}\Delta_{\rm mid}>0$.  The compensated kernel therefore has the smaller magnitude of signed integrated error: $+0.03047$ for BP and $-0.01500$ for $M_{0,2}$.  The corresponding secondary squared-bias contrast is $J_U(M_{0,2})-J_U(M_{\rm BP})=-2.016\times10^{-4}$, with 95\% interval $[-2.631,-1.400]\times10^{-4}$.

\begin{figure*}[t]
\includegraphics[width=\textwidth]{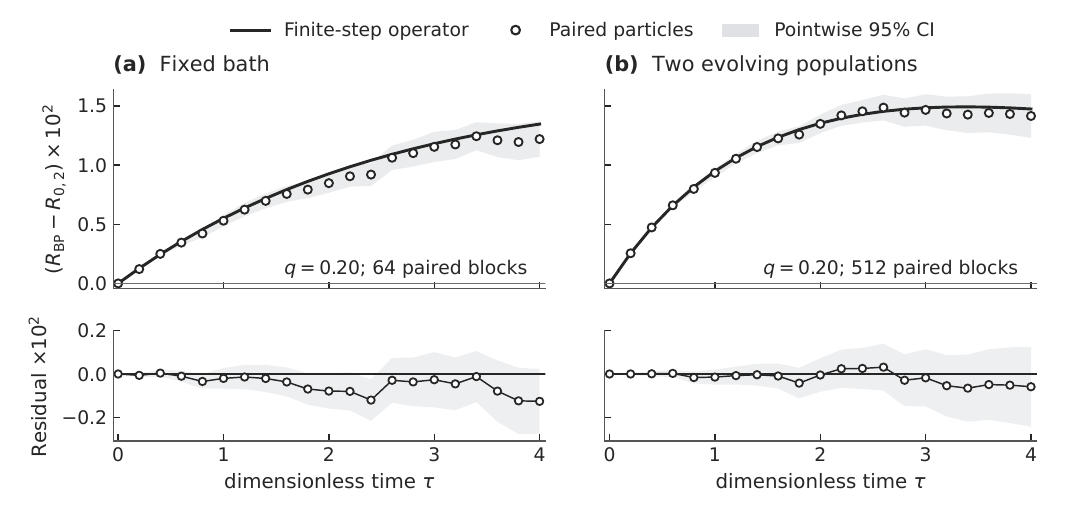}
\caption{Time-resolved BP-minus-$M_{0,2}$ correction at $q=0.20$ for (a) tagged-particle relaxation in a fixed bath and (b) two freely evolving populations. Upper panels show paired particle means (symbols), pointwise Student-$t$ 95\% intervals (shading), and finite-step operator predictions (lines). Lower strips show particle-minus-operator residuals. The calculations use 64 and 512 paired blocks, respectively; integrated comparisons are listed in Table~\ref{S:tab:response-tests}.}
\label{S:fig:certificates}
\end{figure*}

The finite-step operator predicts a correction $A_{\rm op}=0.04608$, while the particle correction is $0.04546$; the residual 95\% interval is $[-0.00300,0.00176]$.  Figure~\ref{S:fig:certificates}(b) shows the time-resolved correction and operator residual; the integrated comparisons appear in Table~\ref{S:tab:response-tests}.

\begin{table*}[t]
\caption{Integrated response tests at $q=0.20$ over $0.2\le\tau\le4$. The squared-bias rows use paired delete-one-block jackknife intervals; the free-decay contrast rows give individual two-sided 95\% Student-$t$ intervals; joint positivity is assessed using Bonferroni-adjusted one-sided familywise lower bounds; and the operator residuals use block-level two-sided Student-$t$ intervals.}
\label{S:tab:response-tests}
\begin{ruledtabular}
\begin{tabular}{llrr}
Response & Quantity & Estimate & 95\% interval\\
\hline
Fixed bath & $10^4[J_U(M_{0,2})-J_U(\mathrm{BP})]$ & $-2.832$ & $[-3.708,-1.957]$\\
Free decay (secondary) & $10^4[J_U(M_{0,2})-J_U(\mathrm{BP})]$ & $-2.016$ & $[-2.631,-1.400]$\\
Free decay & $10^2\Delta_{\rm sep}$ & $4.546$ & $[4.308,4.784]$\\
Free decay & $10^2\Delta_{\rm mid}$ & $0.7733$ & $[0.5477,0.9990]$\\
Fixed bath & $10^3(A_{\rm particle}-A_{\rm op})$ & $-1.805$ & $[-4.092,0.4830]$\\
Free decay & $10^3(A_{\rm particle}-A_{\rm op})$ & $-0.6192$ & $[-3.000,1.761]$\\
\end{tabular}
\end{ruledtabular}
\end{table*}

\FloatBarrier
\subsection{Driven fixed-drift response and radial feedback}
\label{S:sec:constant-flux}

Let the relative group drift be
\begin{equation}
 \begin{aligned}
 D&=U_{a,z}-U_{b,z}=\pm D_0,\\
 D_0&=0.05(T/m)^{1/2}=0.0354v_t.
 \end{aligned}
 \label{S:eq:fixedD}
\end{equation}
After each stochastic cross-collision step, a spatially uniform group impulse, equal and opposite for the two populations, restores Eq.~\eqref{S:eq:fixedD} exactly.  The impulse changes only the group means, not any peculiar velocity.  Its required relative acceleration $g$ defines the steady drag coefficient
\begin{equation}
 \lambda=\frac{g}{D_0}.
 \label{S:eq:resistance}
\end{equation}
The two signs are evolved from a common microstate, and their central difference isolates the component of the drag response that is odd in $D_0$.

Write the orthonormal finite-step matrix in block form, separating the drift coordinate from higher radial modes,
\begin{equation}
 K_\mu(q)=
 \begin{pmatrix}
 k_{00}&k_{0h}\\
 k_{h0}&K_{hh}
 \end{pmatrix}.
 \label{S:eq:blockK}
\end{equation}
The drift coordinate is $d=D/2$.  Holding $d$ fixed while allowing the higher-radial-mode amplitudes to evolve gives
\begin{align}
 \bm h_{n+1}&=K_{hh}\bm h_n+k_{h0}d,\notag\\
 \bm h_\mu^*&=(I-K_{hh})^{-1}k_{h0}d.
 \label{S:eq:hiddensteady}
\end{align}
The coordinate impulse per step is $d-k_{00}d-k_{0h}\bm h_\mu^*$.  Factors of two cancel between relative acceleration and relative drift, yielding
\begin{equation}
 \boxed{
 \lambda_\mu^{\rm op}(q)=
 \frac{1-k_{00}-k_{0h}(I-K_{hh})^{-1}k_{h0}}{q}.}
 \label{S:eq:finite-resistance}
\end{equation}
For the continuous generator
\begin{equation}
 L=
 \begin{pmatrix}
 L_{00}&L_{0h}\\
 L_{h0}&L_{hh}
 \end{pmatrix},
\end{equation}
the analogous result is
\begin{equation}
 \boxed{
 \lambda_L=-\left(L_{00}-L_{0h}L_{hh}^{-1}L_{h0}\right).}
 \label{S:eq:landau-resistance}
\end{equation}
This Schur complement is the inverse zero-frequency susceptibility.

All matrices used below have stable, contractive higher radial blocks.  Increasing $N_r$ from 10 to 12 changes the drag coefficient by less than $2.9\times10^{-9}$ in all displayed cases, and an independent analytic $4\times4$ Landau block agrees with the numerical block within the stated $2\times10^{-6}$ tolerance.

\paragraph{Conditional estimator and constraints.}
\label{S:sec:rb}

For pre-collision pair $p$, let $\bm u_p=\bm v_{a,p}-\bm v_{b,p}$.  Axisymmetry gives
\begin{equation}
 \avg{u'_{p,z}\mid\bm u_p}=[1-M(s_p)]u_{p,z}.
\end{equation}
Consequently the conditional mean loss of relative drift and the corresponding acceleration are
\begin{align}
 \delta D_n^{\rm cond}
 &=\frac1N\sum_{p=1}^{N}M(s_p)u_{p,z},\notag\\
 g_n^{\rm cond}&=\frac{\delta D_n^{\rm cond}}{q}.
 \label{S:eq:conditional-estimator}
\end{align}
This Rao--Blackwellized conditional estimator removes random azimuthal noise while retaining the realized pre-collision state.  The dynamics still use the actual random pair rotations, so the accumulated constraint impulse supplies a second, noisier estimator of the same drag coefficient based on the impulse.

The drift reset applies $+\delta D/2$ to every $a$ particle and $-\delta D/2$ to every $b$ particle.  It restores $D$ while preserving total momentum and every peculiar velocity.  Because maintaining a drift produces frictional heat, a common factor
\begin{equation}
 c_T=\sqrt{E_{\rm th,0}/E_{\rm th}}
 \label{S:eq:gamma}
\end{equation}
rescales the peculiar velocities of both groups around their instantaneous means.  This leaves $D$ and total momentum unchanged.  The maximum recorded rescaling amplitude is $|c_T-1|=5.40\times10^{-5}$.  Residuals in the drift reset, momentum, and energy balance remain at floating-point levels.  Pairwise conservation refers to the collision update.  The drift reset and thermal rescaling are external constraints.

\paragraph{BP and compensated response.}
\label{S:sec:direct-cf}

\begin{figure*}[t]
 \includegraphics[width=\textwidth]{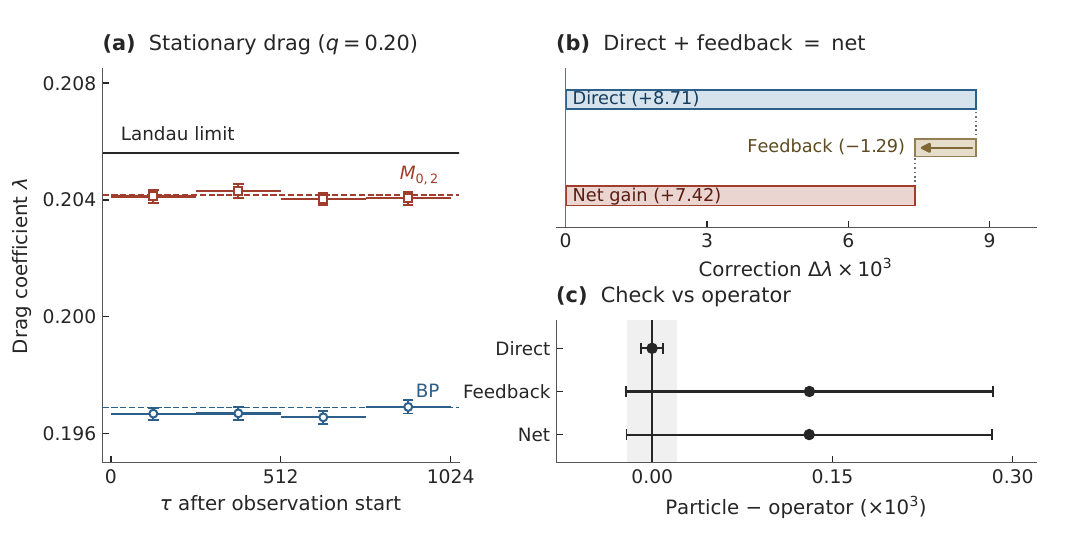}
\caption{Stationary drag and state feedback at $q=0.20$ from 256 paired blocks. (a) Conditional drag means in four consecutive windows of width $\Delta\tau=256$ after burn-in; vertical bars are pointwise Student-$t$ 95\% intervals. Dashed lines show finite-step operator predictions and the solid line the Landau value. (b) Direct, higher-radial-mode, and total corrections to the drag coefficient; the higher-radial-mode contribution offsets 14.9\% of the direct correction. (c) Particle-minus-operator residuals with 95\% intervals.}
 \label{S:fig:constant-checks}
\end{figure*}

We compare BP and $M_{0,2}$ at $q=0.20$ and $D_0/v_t=0.0354$ using 256 paired blocks per kernel and 65536 particles per population.  Each system first evolves through $\Delta\tau=1024$ to establish a steady state, and statistics are then accumulated over the next $\Delta\tau=1024$.  Within each paired block, the two kernels use the same random streams.  Before evaluating drag, we verify stationarity: the 95\% intervals for the difference between the second and first halves are $[-1.762,2.696]\times10^{-4}$ for BP and $[-3.715,0.505]\times10^{-4}$ for $M_{0,2}$, both inside the a priori $\pm5\times10^{-4}$ band.  The response contrasts are then defined for each estimator and block by
\begin{align}
 \Delta_{\lambda,b}&=\widehat\lambda_{{0,2},b}-\widehat\lambda_{{\rm BP},b},\notag\\
 \Delta_{{\rm mid},b}&=\lambda_L-\frac{\widehat\lambda_{{\rm BP},b}+\widehat\lambda_{{0,2},b}}2.
 \label{S:eq:contrasts}
\end{align}
Positive expectations of both contrasts imply
\begin{equation}
 (\lambda_{\rm BP}-\lambda_L)^2-(\lambda_{0,2}-\lambda_L)^2
 =2\Delta_\lambda\Delta_{\rm mid}>0.
\end{equation}
The conditional estimates are $\Delta_\lambda=0.0074186$ with familywise lower bound 0.0072665 and $\Delta_{\rm mid}=0.0051886$ with lower bound 0.0051112.  The impulse estimator provides a second, noisier estimate from the same trajectories. Figure~\ref{S:fig:constant-checks}(a) displays the conditional drag over the four recorded observation windows.

Evaluating both kernels on the same realized states separates the conditional correction into a direct transport-moment contribution and feedback through higher radial modes:
\begin{align}
 \delta\lambda_{\rm direct}&=0.0087124,
 &\delta\lambda_{\rm direct}^{\rm op}&=0.0087126,\notag\\
 \delta\lambda_{\rm state}&=-0.0012938,
 &\delta\lambda_{\rm state}^{\rm op}&=-0.0014246,\notag\\
 \delta\lambda_{\rm total}&=0.0074186,
 &\delta\lambda_{\rm total}^{\rm op}&=0.0072880.
 \label{S:eq:direct-state}
\end{align}
Feedback through higher radial modes reduces the direct correction to the drag coefficient by 14.9\% (16.4\% in the finite-step operator), while the total correction remains positive.  The operator values are consistent with the particle decompositions within the reported uncertainty.

\subsection{Macroscopic scaling and its application window}
\label{S:sec:nanbu-drag}

To connect the local coefficients with the steady drag observable, we use the constrained propagator and Schur-complement formulation developed in Sec.~\ref{S:sec:constant-flux}.  Here the full angular Nanbu kernel is evaluated with the same $\ell=1$, $N_r=12$ constrained propagator used for BP.  The integration over relative speed is split at $s=1$.  Gauss--Legendre and Gauss--Laguerre rules resolve the broad angular regime and the narrow forward-scattering regime, respectively.  The resulting matrix is inserted into Eq.~\eqref{S:eq:finite-resistance}.

Fits to the three smallest points ($1.953125\times10^{-4}\le q\le7.8125\times10^{-4}$) yield $q^{0.652}$ for Nanbu and $q^{0.667}$ for BP, approaching the exact local boundary-layer scaling $q^{2/3}$ as $q\to0$, while pre-asymptotic corrections reduce the coupled ratio to 3.0--3.5 over $q=0.04$--0.2.  A fixed-polar-angle kernel matching the mean cosine $\cos\chi=e^{-s}$ tracks the full Nanbu deficit within $0.07\%$, showing that this $\ell=1$ drag response is governed almost entirely by the first transport moment $M(s)$.

Radial and angular refinements leave the displayed drag coefficients unchanged at the reported digits.  Matrix asymmetry remains at floating-point roundoff.

To connect $q$ with a reported PIC--MCC step, the nonrelativistic convention used here is
\begin{equation}
 K_{ab}=\frac{n_b Z_a^2Z_b^2e^4\ln\Lambda}
 {4\pi\epsilon_0^2\mu_{ab}^2},
 \qquad \mu_{ab}=\frac{m_am_b}{m_a+m_b}.
 \label{S:eq:physical-K}
\end{equation}
For equal electrons, $\mu_{ee}=m_e/2$ and
\begin{equation}
 q_{ee}=\frac{n_e e^4\ln\Lambda}{\pi\epsilon_0^2m_e^2}
 \frac{\Dt_{\rm coll}}{(2T_e/m_e)^{3/2}}.
 \label{S:eq:qee}
\end{equation}
A published homogeneous PIC--MCC thermalization calculation uses $n_e=n_i=10^{30}\,\mathrm{m}^{-3}$, initial $T_e=150\,\mathrm{eV}$, $\ln\Lambda=3$, and $\omega_{pe}\Dt=0.1$, and equilibrates near $100\,\mathrm{eV}$~\cite{Angus2023Implicit}.  Taking the reported step as the collision-update interval gives $\Dt=1.773\times10^{-18}\,\mathrm{s}$ and
\begin{equation}
 q_{ee}=0.0447\quad(150\,\mathrm{eV}),
 \qquad q_{ee}=0.0822\quad(100\,\mathrm{eV}).
 \label{S:eq:published-q}
\end{equation}
Under this identification, the published calculation lies within the $q$ range studied here ($q_{ee}=0.045$--0.082, $q_{ei}=0.011$--0.021).

\subsection{Timestep scaling and step halving}
\label{S:sec:step-halving}

The common $N_r=12$ BP/$M_{0,2}$ scan shown in Fig.~2(c) of the Letter extends from $q=0.2$ down to $0.003125$.  The separate Nanbu scan reaches $q=1.953125\times10^{-4}$ as described in Sec.~\ref{S:sec:nanbu-drag}.  Over $q=0.003125$, $0.00625$, and $0.0125$, the fitted exponents are 0.666 for BP and 1.292 for $M_{0,2}$.

Adding one or two larger steps changes the fitted exponents by less than 0.008, and radial and quadrature refinements are below the displayed precision.

For Nanbu, the converged deterministic references are
\begin{align}
 \lambda_{\rm N}(0.10)&=0.187701,\notag\\
 \lambda_{\rm N}(0.05)&=0.193676,\notag\\
 \lambda_L&=0.205604.
 \label{S:eq:nanbu-halving-values}
\end{align}
The observed change is $2.91\%$ of $\lambda_L$, while the finer result remains $5.80\%$ below Landau.  The ratio of the remaining fine-step bias to the observed coarse-to-fine change is therefore 2.00.  Nanbu retains larger pre-asymptotic corrections: this ratio decreases from 2.00 to 1.81 over the refinement sequence toward the $q^{2/3}$ asymptotic value $1/(2^{2/3}-1)=1.702$.  The corresponding BP change and remaining bias are $0.99\%$ and $1.70\%$, giving a ratio 1.72.  For $M_{0,2}$, the change and remaining bias are $0.172\%$ and $0.124\%$, giving a ratio 0.723, while the local $q^{4/3}$ value is 0.658.  These values characterize the displayed finite-step window.

\subsection{Unequal-mass extension: electron--proton thermalization}
\label{S:sec:published-thermalization}

To examine unequal-mass energy exchange, we construct a collision-only benchmark matching the physical parameters (density, temperatures, Coulomb logarithm, and macro timestep) of a published PIC--MCC study~\cite{Angus2023Implicit}, while isolating the collision operator from positions, grid fields, and the PIC advance.

The benchmark uses the standard TA angle law in Eqs.~\eqref{S:eq:TA-angle} and \eqref{S:eq:TA-transfer}~\cite{TakizukaAbe1977,Wang2008}.  Fourfold TA subcycling applies the same law at $s/4$ in four conservative rotations, forming the composed update in Eq.~\eqref{S:eq:subcycling-effective}.  The cross-species thermal scale is
\begin{equation}
 q_{ei}=\frac{K_{ei}\Dt}
 {[2(T_e/m_e+T_i/m_i)]^{3/2}},
\end{equation}
which rises from 0.01119 initially to 0.02055 near $T_e=T_i=100\,\mathrm{eV}$.

Each block begins with exactly recentered and temperature-rescaled Maxwell samples at $T_e=150\,\mathrm{eV}$ and $T_i=50\,\mathrm{eV}$.  Every macro step independently re-pairs and applies $e$--$e$, $i$--$i$, and $e$--$i$ sweeps in that order.  Thus self-collisions have zero direct effect on their species scalar energy but can reshape the velocity distributions and thereby affect subsequent cross-collisions.  TA and $M_{0,2}$ use 128 paired blocks with 512 particles per species; TA$\times4$ uses 64 independently seeded blocks with the same particle count.  All methods are advanced for 65000 macro steps to $\omega_{pe}t=6500$.

\begin{figure*}[t]
 \includegraphics[width=\textwidth]{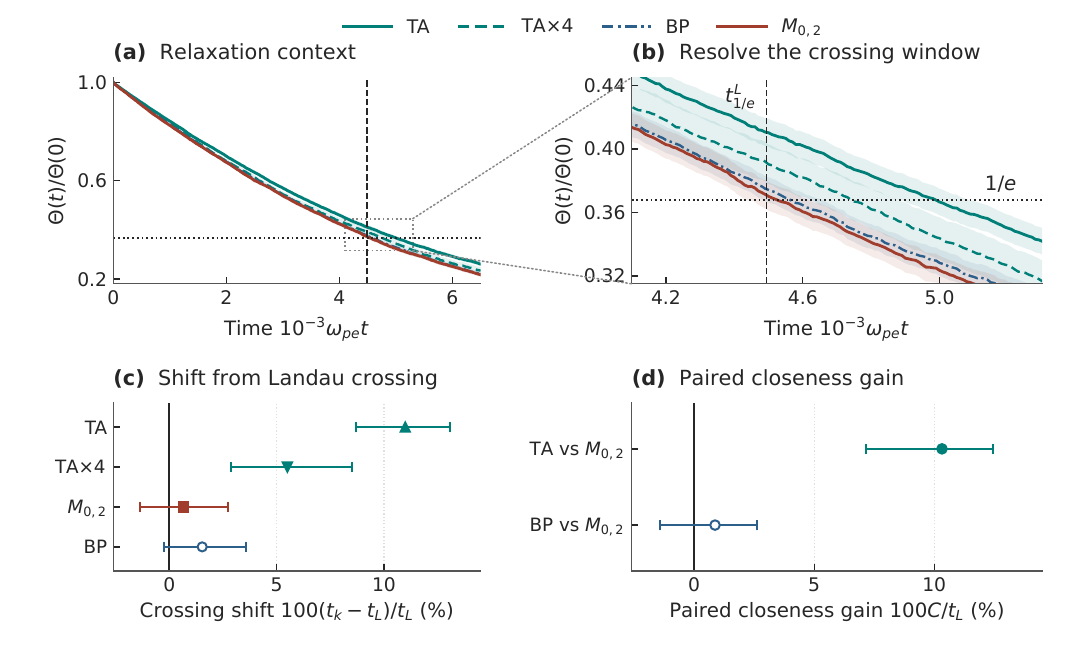}
\caption{Collision-only unequal-mass thermalization. (a) Ensemble-mean temperature difference with pointwise bands of $1.96$ standard errors. (b) Enlargement of the $1/e$ crossing window. Dotted and dashed lines mark the $1/e$ level and the Maxwellian Landau closure crossing. (c) E-folding-time shifts from the closure with whole-block bootstrap 95\% intervals. (d) Paired difference in absolute deviations from the closure reference, $|t_{1/e}^{k}-t_{1/e}^{L}|-|t_{1/e}^{0,2}-t_{1/e}^{L}|$, for $k=\mathrm{TA}$ and BP; positive values indicate that $M_{0,2}$ is closer to the reference.}
 \label{S:fig:published-thermalization}
\end{figure*}

Let $\Theta(t)=T_e(t)-T_i(t)$ and define $t_{1/e}$ from the crossing of the ensemble-mean curve, $\Theta(t_{1/e})=\Theta(0)/e$.  Uncertainty is estimated from 10000 whole-block bootstrap samples.  The reference $t_{1/e}^{L}=4494.09$ is the Maxwellian Landau energy-exchange closure evaluated with the same physical normalization.  Figure~\ref{S:fig:published-thermalization}(a) displays the overall ensemble-mean temperature difference, and Fig.~\ref{S:fig:published-thermalization}(b) resolves the $1/e$ crossing window.

The resulting e-folding times, reported as $\omega_{pe}t$, are
\begin{align}
 t_{1/e}^{\rm TA}&=4988.03\ [4884.11,5081.82],\notag\\
 t_{1/e}^{\rm TA4}&=4741.32\ [4624.34,4875.64],\notag\\
 t_{1/e}^{0,2}&=4524.05\ [4433.19,4617.45],
\end{align}
where brackets are whole-block bootstrap 95\% intervals.  Relative to the closure, the point shifts are $+10.99\%$, $+5.50\%$, and $+0.67\%$ [Fig.~\ref{S:fig:published-thermalization}(c)].  The paired difference in absolute deviations from the Maxwellian-closure reference,
\begin{equation}
 C=|t_{1/e}^{\rm TA}-t_{1/e}^{L}|
 -|t_{1/e}^{0,2}-t_{1/e}^{L}|
\end{equation}
is 463.98 with 95\% interval $[320.91,558.70]$, so the compensated kernel is closer to this reference on the stated e-folding-time observable [Fig.~\ref{S:fig:published-thermalization}(d)].

For BP, 128 paired blocks with 512 particles per species give
\begin{equation}
 t_{1/e}^{\rm BP}=4563.06\ [4484.13,4654.68],
\end{equation}
$+1.53\%$ from the closure.  TA has a larger absolute deviation from the closure reference than BP, with a 95\% interval $[297.50,531.04]$ for their paired difference; the corresponding BP--$M_{0,2}$ interval $[-64.25,117.91]$ spans zero.  Across all runs, the maximum relative total-energy error is $4.02\times10^{-11}$.

\section{Implementation transfer and reproducibility}
\label{S:sec:implementation}

\subsection{WarpX implementation check}
\label{S:sec:production}

The boundary-layer figure in the Letter combines deterministic integration over the collision-partner velocity distribution with WarpX pair updates~\cite{Vay2018,WarpXCode}.  A test at low relative speed uses two electron species at 5 eV and evaluates the nonrelativistic regime of WarpX's Perez collision operator~\cite{Perez2012}.  Figure~1(d) of the Letter and Fig.~\ref{S:fig:cross-domain-closure}(a) show the same diffusion-trace error,
\[
 \mathcal E_{\Tr B}(q)
 =\left|\frac{\Tr B_q-\Tr B_L}{\Tr B_L}\right|.
\]
Figure~1(d) displays its timestep scaling, while Fig.~\ref{S:fig:cross-domain-closure}(a) additionally resolves the difference between the WarpX pair updates and deterministic integration over partner velocities.  At low $q$, this local response follows the $\Order(q^{2/3})$ scaling for BP and the predicted $q^{4/3}$ remainder for $M_{0,2}$.  The analytic curves are regenerated from the archived quadrature, while the symbols and intervals are recomputed from the archived aggregate of pair updates over 32 seeds.  The lower-panel residual measures the relative difference between the WarpX pair updates and deterministic integration over partner velocities.  It is distinct from $\mathcal E_{\Tr B}$, which measures the physical timestep error relative to the Landau diffusion-tensor trace.

Additional checks vary the endpoint $b$ across the $M_{0,b}$ family and exercise the full WarpX cell-level collision implementation.  Relative to the $b=2$ endpoint, the predicted ratio of next-order coefficients is $(2/b)^{4/3}$, and the ratios measured over the finite $q$ window agree with this prediction within their confidence intervals across seed blocks.  In the full implementation, the ratio of $M_{0,2}$ and BP errors in the trace of the diffusion tensor agrees with deterministic integration over partner velocities at the tested strengths, as shown in Fig.~\ref{S:fig:full-cell}(c) (yielding $>89\%$ to $96.5\%$ error suppression relative to BP).

\subsection{CMC-COSMIC cross-domain check}
\label{S:sec:cmc-closure}

An analogous structure arises in H\'enon-type stellar-cluster Monte Carlo (CMC) relaxation for dense stellar systems: the encounter strength is inverse cubic and the update is bounded~\cite{Henon1971,Giersz1998,Rodriguez2022}.  We compare the public CMC-COSMIC implementation with the analytic prediction at the level of individual relaxation pair updates~\cite{CMCCode}.  An archived 100-seed check verified that the study-specific diagnostics did not alter the physical state or random-number evolution~\cite{FractionalTimestepArchive2026}.

\begin{figure*}[t]
 \includegraphics[width=\textwidth]{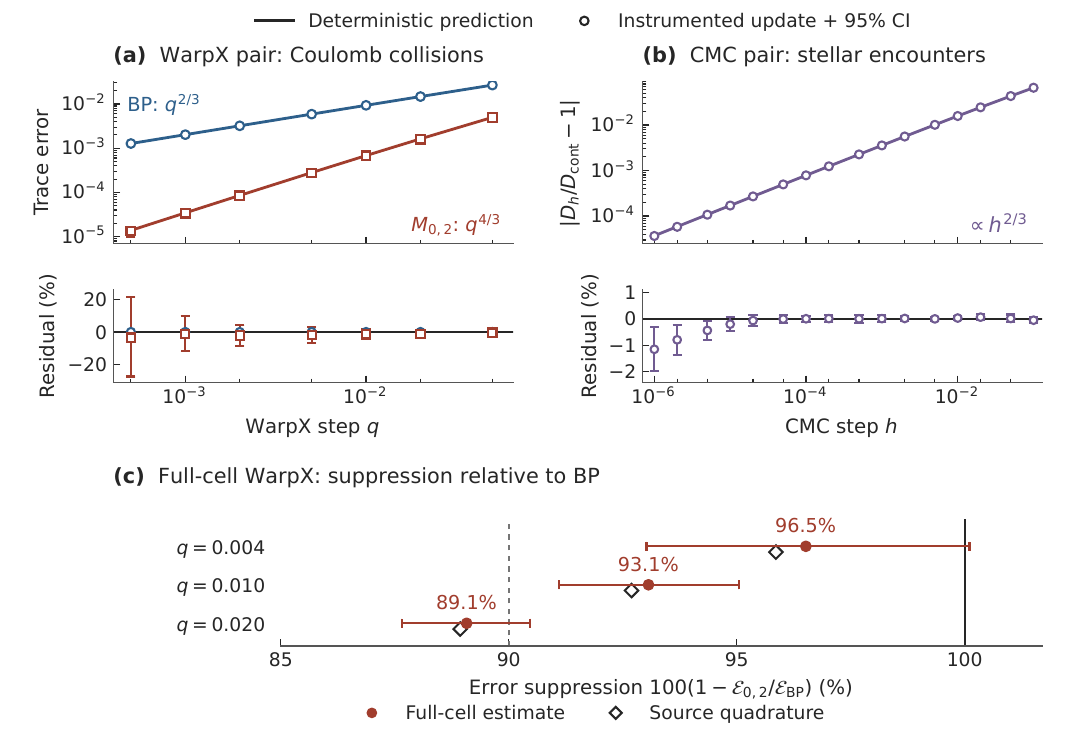}
\caption{Cross-code and full-cell verification of fractional timestep errors. (a) Relative diffusion-trace errors in WarpX pair updates. (b) Scalar diffusion errors in CMC stellar encounters. Dashed curves are analytic predictions, and symbols are implementation results with 95\% intervals (smaller than symbols in main panels). The lower strip in (a) shows $100(\mathcal E_{\rm impl}/\mathcal E_{\rm quad}-1)$, where $\mathcal E_{\rm quad}$ is the prediction from deterministic integration over partner velocities. The lower strip in (b) shows the corresponding implementation-to-analytic-prediction residual. (c) Suppression of the BP diffusion-trace error in the complete WarpX cell-level collision update; circles with 95\% intervals are full-cell estimates and open diamonds are deterministic partner-quadrature predictions. CMC application-scale values are listed in Table~\ref{S:tab:cmc-shells}.}
 \label{S:fig:productionchecks}
 \label{S:fig:cross-domain-closure}
 \label{S:fig:full-cell}
\end{figure*}

In the CMC scalar diffusion convention, the implemented deflection satisfies
\begin{align}
 \beta_{\rm raw}&=\frac{\pi}{2}\sqrt{\frac{\Dt}{T_{\rm rel,12}}},
 &\beta&=\min(\beta_{\rm raw},\pi/2),\notag\\
 T_{\rm rel,12}&\propto w^3,
 &s&=\frac{\beta_{\rm raw}^2}{4}\propto\frac{\Dt}{w^3}.
\end{align}
Its bounded scalar transport factor is
\begin{equation}
 M_{\rm CMC}(s)=
 \begin{cases}
  \sin^2\!\sqrt{s},&s\le\pi^2/16,\\
  1/2,&s>\pi^2/16.
 \end{cases}
 \label{S:eq:cmc-transfer}
\end{equation}
This scalar convention is $M_{\rm CMC}=(1-\cos\beta)/2$, with the factor of two carried by the diffusion prefactor.  The corresponding leading boundary-layer coefficient is
\begin{align}
 I_{\rm CMC}
 &=\frac13\int_0^\infty
 [M_{\rm CMC}(s)-s]s^{-8/3}\,\dd s\notag\\
 &=-0.744346.
 \label{S:eq:cmc-mellin}
\end{align}
With two independent equal-mass Maxwellians of one-dimensional dispersion $\sigma$, let $h=K\Dt/\sigma^3$ and $r=w/\sigma$.  With $D_{\rm cont}=K/(\sqrt\pi\sigma)$, the finite-$h$ relative diffusion error used as the analytic prediction is
\begin{align}
 \left|\frac{D_h-D_{\rm cont}}{D_{\rm cont}}\right|
 &=-\frac1{2h}\int_0^\infty r^4e^{-r^2/4}\notag\\[-2pt]
 &\quad\times[M_{\rm CMC}(h/r^3)-h/r^3] \,\dd r\notag\\
 &=-\frac12 I_{\rm CMC}h^{2/3}+o(h^{2/3}).
 \label{S:eq:cmc-finite-h}
\end{align}

Using eight CMC seed blocks and $2{,}097{,}152$ pair updates per point at 16 values of $h$, the largest implementation-to-prediction residual is $1.15\%$ [Fig.~\ref{S:fig:cross-domain-closure}(b)].

The code-specific parameters $h$ and $q$ test the transferability of the common inverse-cubic boundary-layer mechanism.  In the CMC snapshot used for the shell calculation, leading-order scalar-diffusion corrections are $0.0083\%$--$0.0963\%$, while the dense-plasma diagnostics examined here exhibit percent-level transport deficits.
The small scalar diffusion deficits estimated for this snapshot reflect the small shell values of $h=K\Dt/\sigma^3$ at the first global timestep, which CMC selects under the most restrictive of its applicable timestep constraints~\cite{Rodriguez2022}.

\begin{table}[t]
\caption{Leading-order diffusion-deficit estimates at representative shells in the CMC snapshot, evaluated as $-I_{\rm CMC}h^{2/3}/2$ using the local-shell values of $h$.}
\label{S:tab:cmc-shells}
\centering
\setlength{\tabcolsep}{7pt}
\begin{tabular}{lrr}
\hline\hline
Shell & $h$ & Deficit (\%)\\
\hline
Core & $1.316\times10^{-4}$ & $0.0963$\\
Half mass & $3.390\times10^{-5}$ & $0.0390$\\
Outer & $3.307\times10^{-6}$ & $0.0083$\\
\hline\hline
\end{tabular}
\end{table}

\subsection{Reproducibility and scope}
\label{S:sec:provenance}

The archive cited as Ref.~\cite{FractionalTimestepArchive2026} contains the data and analysis scripts underlying the reported comparisons, together with the software versions and study-specific modifications needed to identify the WarpX and CMC-COSMIC calculations.

The fixed-bath, free-decay, fixed-drift, and thermalization simulations use independent seeds and configurations.  The archived scripts rebuild the deterministic references and reanalyze the retained block data.

\bibliography{references}